\documentclass{aa}  
\usepackage{graphicx}
\usepackage{txfonts}
\PassOptionsToPackage{hyphens}{url}
\usepackage[breaklinks]{hyperref}
\usepackage{xurl}
\usepackage{changes}
\usepackage{natbib}
\usepackage{pdflscape}
\usepackage{multicol}
\usepackage{graphicx}
\usepackage{todonotes}
\usepackage{longtable}
\usepackage{supertabular,booktabs}
\usepackage{orcidlink} 
\newcommand{\loggf}{\ensuremath{\log\,gf}}
\newcommand{\logg}{\ensuremath{\log\,g}}
\def\teff{$T\rm_{eff}$}
\newcommand{\kms}{$\rm km s ^{-1}$}

\begin{document} 

\title{First sulfur abundances in the Carina dwarf spheroidal galaxy}
\titlerunning{}

\author{
F.~Lucertini \inst{\ref{eso}}\orcidlink{0000-0002-8785-0109} \and
E.~Caffau \inst{\ref{lira}}\orcidlink{0000-0001-6011-6134} \and
P.~Bonifacio \inst{\ref{lira}}\orcidlink{0000-0002-1014-0635} \and
L.~Sbordone \inst{\ref{eso}}\orcidlink{0000-0002-2285-8708} \and
L.~Monaco\inst{\ref{unab}}\orcidlink{0000-0002-3148-9836}
}

\institute{
ESO - European Southern Observatory, Alonso de Córdova 3107, Vitacura, Santiago, Chile \label{eso} \and
LIRA, Observatoire de Paris, Université PSL, Sorbonne Université, Université Paris Cité, CY Cergy Paris Université, CNRS,
92190 Meudon, France \label{lira} \and
Universidad Andres Bello, Facultad de Ciencias Exactas, Departamento de Física y Astronomía, Instituto de Astrofísica, Autopista
Concepción-Talcahuano, 7100 Talcahuano, Chile \label{unab}
}

   \date{Received November 23, 2026; accepted December 16, 2026}

  \abstract
{Being a volatile $\alpha$-element, sulfur (S) can be exploited as a cosmic clock and proxy for high-redshift systems in galactic archaeology studies. Its behavior has been extensively explored in the major components of our Galaxy, but its abundances have been reliably measured in only one Local Group (LG) dwarf Spheroidal (dSph) galaxy, Sculptor (Scl).}
{We measured S abundances in the Carina (Car) dSph and compare our results with Scl dSph and the Milky Way (MW).}
{We observed red giant branch stars with FLAMES/GIRAFFE to detect and measure the S lines of multiplet 1. Using SYNTHE and ATLAS9 models, we derived S abundances from the equivalent width (EW) of the \ion{S}{i} line at 921.2 nm. We estimated and applied non-local thermodynamic equilibrium (NLTE) corrections.}
{We obtained S abundances for 11 stars at $-2.08 \leq$ [Fe/H] $\leq -1.63$.
Our sample shows a plateau at [S/Fe]$_{\rm LTE} =0.99 \pm 0.25$, which decreases to a value consistent with core-collapse supernova (ccSN) enrichment after applying NLTE corrections, [S/Fe]$_{\rm NLTE} =0.58 \pm 0.22$. The median uncertainty of about $\sim 0.3$ dex is mainly dominated by the EW measurement.}
{In the metallicity range covered by our sample, S behaves as the other $\alpha$-elements (Mg, Si, and Ca) in Car, within the uncertainties, and we are not able to locate a knee-position in the [S/Fe] versus [Fe/H] diagram. The Car plateau agrees with the MW one, suggesting a similar initial mass function for Car at the earliest epochs and the early Galactic halo. Moreover, Car stars are S-rich with respect to those of Scl, reflecting the different star formation histories of the two systems.}

\keywords{(Galaxies:) Local Group -- Galaxies: individual: Carina dSph galaxy -- Stars: abundances -- Techniques: spectroscopic}
   \maketitle
\section{Introduction}
The chemical enrichment histories of dwarf spheroidal (dSph) galaxies encode crucial information about nucleosynthetic processes, stellar evolution, and the early evolution of low-mass systems. As the nearest and well-resolved examples of ancient, metal-poor stellar populations, Local Group (LG) dSphs are essential laboratories for testing models of galactic chemical evolution (GCE), for constraining the stellar yields \citep{2009ARA&A..47..371T, 2011ApJ...727...79K,2016ApJ...829...86S} and for investigating the assembly history of galaxies \citep{1984Natur.311..517B,1993MNRAS.264..201K, 2005ApJ...632..872R, 2005ApJ...635..931B, 2008MNRAS.391...14D}.

Among the chemical tracers, $\alpha$-elements occupy a privileged role. Their abundance ratios relative to iron are interpreted as a cosmic clock for the relative contributions of core-collapse supernovae (ccSNe), which enrich the interstellar medium on short timescales, and type-Ia supernovae (SNe Ia), which inject iron-peak elements on delayed timescales. The characteristic "knee" in [$\alpha$/Fe] versus [Fe/H] observed in dSphs, occurring at lower metallicities than in the Milky Way (MW) halo, has been interpreted as evidence of slower star formation rates and shallower gravitational potential wells in these systems \citep{2006A&A...453...67L,2018A&A...616A..96R}.

Sulfur (S) stands out among the $\alpha$-elements, making it uniquely valuable for chemical evolution studies, yet it remains among the least explored in dSph systems. Produced predominantly in massive stars and ejected by ccSNe, S is expected to follow other $\alpha$-elements in its nucleosynthetic origin and behavior \citep{1995ApJS..101..181W,2018ApJS..237...13L, 2020ApJ...900..179K}. 
What sets S apart from other $\alpha$-elements is its volatile nature. This means that [S/Fe] measurements are immune to the dust depletion corrections that introduce systematic uncertainties into abundance determinations based on refractory elements, both in nearby galaxies and in high-redshift systems as damped Lyman-$\alpha$ \citep{2000ApJ...536..540C, 2005ARA&A..43..861W, 2022Natur.606...59B}. A robust and reliable measurement of [S/Fe] in LG dSphs is therefore a prerequisite for interpreting the connection between stellar and gas-phase systems across cosmic time.

\begin{figure*}[t]
    \centering
    \includegraphics[width=1\linewidth]{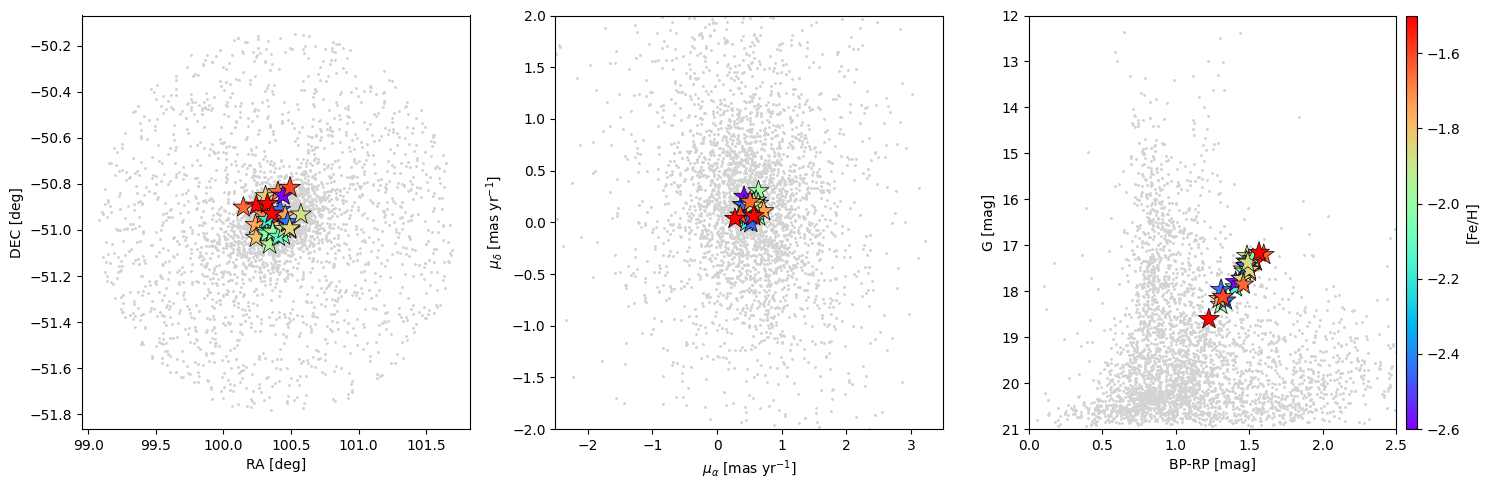}
    \caption{Properties of stars analyzed in this work (stars colored by metallicity). The $Gaia$ data release 3 data for the Car dSph galaxy are reported in the background (gray points). }
    \label{fig:cmd}
\end{figure*}

Despite the potential of S, the number of its abundance measurements in stars of LG dSphs remains very limited. This scarcity arises from observational challenges: the strongest S diagnostic lines in cool giant spectra are the multiplet 1 (Mult.) near 920 nm, which falls in a spectral region strongly affected by telluric absorption. The weaker optical lines near 675 nm and 869 nm require high signal-to-noise (S/N) spectra and are not visible at typical dSph metallicities.
As a result, reliable [S/Fe] measurements have been obtained for a limited sample of stars in Sculptor (Scl) dSph \citep{2015A&A...580A.129S, 2018A&A...615A.137S}. 
Recently, the Apache Point Observatory Galactic Evolution Experiment (APOGEE; \citealt{2017AJ....154...94M}) survey presented S abundances in the MW halo substructures and dSph galaxies (\citealt{2023MNRAS.520.5671H, 2026ApJ...998..117S}). However, APOGEE's spectral range enables estimating S abundances from the near-infrared (NIR) lines at 1541 and 1547 nm, which are unaffected by telluric lines but are weak and blended with CN and CO molecular bands. The automated APOGEE pipeline struggles with weak, blended features, so APOGEE S estimates are often unreliable, with large scatter and systematic errors.\\
As a consequence, Scl is the only reference LG dSph with reliable S measurements. While this is an invaluable first step, it leaves open questions of whether Scl's S trend is representative of dSphs or reflects its particular enrichment history.
Extending S measurements to even one additional system would enable a first cross-system comparison and begin to establish whether [S/Fe] behaves as a universal $\alpha$-element tracer in dSphs.

The Carina (Car) dSph is an especially interesting target. At a distance of $\sim$106 kpc \citep{2009AJ....138..459P, 2020A&A...641A.127R}, it is one of the most distant dSphs, but its red giant branch (RGB) members are sufficiently bright for obtaining high-quality spectra.
Car's star formation history (SFH) is uniquely complex among the classical dSphs. Photometric studies reveal at least two, and possibly three, distinct star-forming episodes separated by extended quiescent periods \citep{2008AJ....135.1580K,2014MNRAS.441.2815V, 2015ApJ...805..103V,2016MNRAS.457.1299K, 2017ApJS..230...28N}. This episodic history offers a rare opportunity to measure how the S abundance evolves across different stellar generations within a single low-mass system.
The comparison with the Scl dSph will reveal whether dSphs share a common S enrichment pattern despite their different SFHs.
Finally, to place dSph S abundances in a broader astrophysical context, a comparison between dSph systems and MW stellar populations is required.
In the MW, [S/Fe] has been measured across a wide metallicity range in all its major components \citep{2004A&A...415..993N, 2010AN....331..725C, 2016PASJ...68...81T, 2017A&A...604A.128D, 2020A&A...634A.136C, 2021A&A...647A.162P, 2022A&A...668A.168C, 2022A&A...657A..29L, 2023A&A...671A.137L, 2025A&A...695A..36L} revealing the same qualitative behavior seen in other $\alpha$-elements. 
Differences in [S/Fe] trends among Car, Scl, and the MW will constrain the chemical evolution and star-formation efficiency of these systems.
In this paper, we present the first measurements of S abundances in stars of the Car dSph galaxy, based on high-resolution spectroscopic observations obtained with FLAMES/GIRAFFE.

\section{Observations and data processing}
Spectroscopic observations of RGB stars in the Car dSph galaxy were carried out with the FLAMES-GIRAFFE spectrograph \citep{2002Msngr.110....1P} in integral field unit (IFU)  mode, mounted at the Very Large Telescope (VLT/UT2; ESO, Paranal, Chile), under the ESO Program ID 110.2435.001.
To detect Mult. 1 S lines, the HR22B grating with a central wavelength of 920.5 nm was used. The final data cover the spectral range 896–942 nm at a resolving power of R = 34200. 
The sample consists of 29 RGB stars previously studied in the literature \citep{venn2012, fabrizio2012, lemasle2012, norris2017}, for which atmospheric parameters, metallicity, and radial velocity (RV) were already available. 
Figure \ref{fig:cmd} shows the stars' properties, and Table \ref{tab:data} lists them.
The sample spans the magnitude range $17.0 < G_{mag} < 18.5 $, metallicity range $-2.6 <$ [Fe/H] $< -1.5$, and effective temperature range $4100 <$ \teff $< 4700$ K.
We divided the targets into two IFU plate configurations by brightness: one plate for the brighter stars ($G_{mag} \leq$ 17.5) and one for the fainter stars ($G_{mag} \geq$ 17.5). We required three one-hour exposures for the bright field and six for the faint field to reach a minimum signal-to-noise ratio of S/N$\sim$ 50, sufficient for a reliable measurement of S.
The data were acquired between December 2022 and February 2023.

Data reduction was performed using the standard ESO GIRAFFE pipeline (version 2.16.8\footnote{https://www.eso.org/sci/software/pipelines/}). 
Because the pipeline-generated reduced data cube returned noisy, low-flux spectra, likely due to sky subtraction, we manually extracted the stellar spectra.
For each star, we summed the flux from the IFU spaxels containing stellar light to reduce the noise.
The IFU mode also enables accurate local sky characterization by identifying spaxels free of stellar flux.
We therefore estimated the sky background from these spaxels and subtracted the mean sky signal from the stellar spectrum to avoid flux loss.

We adopted the literature RVs to correct the individual spectra to the rest frame.
For a few stars, we find small differences ($\Delta$RV in Table \ref{tab:data}) between the literature RVs and the shifts required to align the observed spectral lines with their rest-frame wavelengths. 
Finally, we co-added the different exposures at the rest frame of each star to obtain the final stellar spectrum.  

\section{Analysis}

We investigated all spectra to determine whether the \ion{S}{i} lines of Mult.\,1 were visible and uncontaminated by telluric absorption. 
This was the case only for the bluest line in the Mult. at 921.2\,nm. 
For this line, we adopted an oscillator strength \loggf\,$= 0.396$ and a lower excitation potential $\chi_{low} = 6.524$ eV.

\begin{figure}
    \centering
    \includegraphics[width=0.9\linewidth]{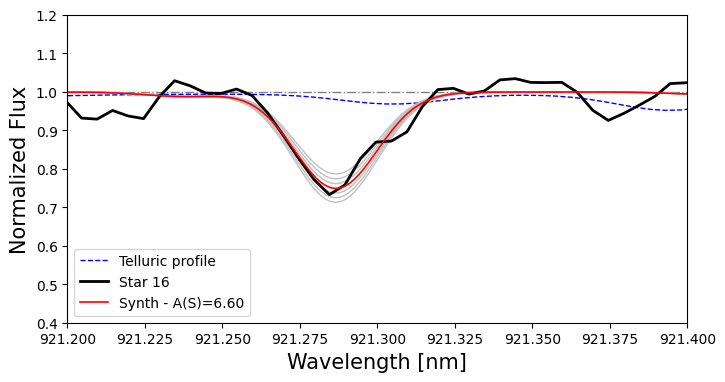}
    \caption{\ion{S}{i} line detected in star 16 (black), compared with the synthetic spectra computed with A(S) = 6.60 (red) $\pm$ 0.3 and varying by 0.1 dex (gray), along with the TAPAS profile (blue).}
    \label{fig:line}
\end{figure}

We then measured the equivalent width (EW) by using IRAF \footnote{IRAF is distributed by the National Optical Astronomy Observatory, which is operated by the Association of Universities for Research in Astronomy (AURA) under a cooperative agreement with the National Science Foundation.}. 
For each star, we computed an ATLAS\,9 model \citep{K05} and used \texttt{SYNTHE} \citep{K05} to generate synthetic spectra using stellar atmosphere parameters from the literature (see Table \ref{tab:data}) and S abundances stepped in 0.1\,dex increments.
From these spectra, we built a theoretical curve of growth and used it to interpolate A(S) from the measured EW.
We are relatively confident in the EW for 11 stars, covering $-2.6 \leq$ [Fe/H] $\leq -1.63$. 
This could be related to a detection bias, since the \ion{S}{i} lines of Mult.\,1 weaken with decreasing metallicity, so at fixed S/N they are measurable only above a minimum EW. Indeed, among the lowest-metallicity stars, 
only a high [S/Fe] produces a detectable line.
Figure \ref{fig:line} shows the S line detected in star 16, superimposed on synthetic spectra computed with A(S) = 6.60$\pm$0.3, and a telluric profile created using Transmissions Atmosphériques Personnalisées pour l'Astronomie (TAPAS; \citealt{tapas}) for the observational night.
We derived A(S) for 11 of the 29 stars (see Table \ref{tab:abu_results}), which constitute our final sample. 

We followed \cite{2005PASJ...57..751T} to derive non-local thermodynamic equilibrium (NLTE) corrections. These authors accounted for the fact that NLTE abundance corrections are sensitive to collisions with H atoms, using the \cite{steenbock1984} generalization of the Drawin formalism \citep{drawin1969}. However, \cite{barklem2011} demonstrated that the Drawin formalism lacks the underlying physics required to accurately describe H-atom collisions. Therefore, \cite{2005PASJ...57..751T} introduced a logarithmic scaling parameter, $h$, testing values from $+1$ down to $-3$ (where  $h = 0$ corresponds to the classical Drawin equation). Because higher collisional rates drive the system toward local thermodynamic equilibrium (LTE), reducing $h$ amplifies the departures from LTE. \cite{2005PASJ...57..751T} provide NLTE corrections ($\Delta_h$) for optical and NIR sulfur transitions across a 210-model atmospheric grid spanning \teff\,$ = 4000\text{--}7000\text{ K}$, \logg\,$ = 1.0\text{--}5.0$, $\xi = 2\text{ km s}^{-1}$, and metallicities from $[\text{Fe/H}] = +0.5$ to $-4.0$. For instance, for a representative giant model (\teff\,$= 4500\text{ K}$, \logg\,$= 2.0$, $[\text{Fe/H}] = -2.0$), their Table 2 yields corrections of $\Delta_{+1} = -0.02$, $\Delta_{0} = -0.11$, $\Delta_{-1} = -0.25$, $\Delta_{-2} = -0.42$, and $\Delta_{-3} = -0.53\text{ dex}$ for the $\text{S\,\textsc{i}}$ 921.2 nm line. Overall, these NLTE corrections are negative and larger in magnitude toward lower \logg, higher \teff, lower metallicities, and enhanced $[\text{S/Fe}]$ ratios \citep{2015A&A...580A.129S}. Adopting $h = -1$, we derived negative, substantial NLTE corrections with $-0.32 \leq \Delta \leq -0.49\text{ dex}$ and mean $\langle \Delta \rangle \sim -0.41\text{ dex}$.
 
To determine the uncertainty on EW, we repeated the measurements with different continuum choices to obtain a range of reasonable EW values, and we used the extremes to estimate the uncertainty in A(S). We derived a typical median uncertainty of about 0.3 dex.
To validate this uncertainty, we ran a Monte Carlo test (see Appendix \ref{apx:MC}), which returned a mean EW error of about 0.2 dex. 
Both methods yield consistent estimates, and we adopted the most cautious value of 0.3 dex as the 1$\sigma$ uncertainty on A(S).

\begin{table}
    \centering
    \caption{Derived sulfur abundances.}
    \begin{tabular}{llllll}
        \hline \hline
        Star & [Fe/H] & $\sigma_{\rm [Fe/H]}$ & A(S) & A(S)\\
        &&&LTE& NLTE\\
        \hline
        2 & -1.63 & 0.12 & 6.90 & 6.43 \\
        10 & -2.08 & 0.15 & 6.00 & 5.63 \\
        16 & -1.75 & 0.17 & 6.60 & 6.15 \\
        18 & -1.80 & 0.14 & 6.15 & 5.74 \\
        23 & -1.69 & 0.18 & 6.25 & 5.81 \\
        28 & -2.03 & 0.18 & 5.80 & 5.48 \\
        32 & -1.95 & 0.12 & 6.10 & 5.70 \\
        33 & -2.03 & 0.16 & 5.80 & 5.48 \\
        34 & -1.98 & 0.15 & 6.60 & 6.11 \\
        41 & -1.88 & 0.16 & 6.28 & 5.78 \\
        49 & -1.85 & 0.19 & 6.55 & 6.13 \\
        \hline \hline
    \end{tabular}
    \label{tab:abu_results}
\end{table}

\section{Discussion}
\subsection{Sulfur behavior in Car dSph galaxy} \label{sec:4.1}
\begin{figure}
    \centering
    \includegraphics[width=1\linewidth]{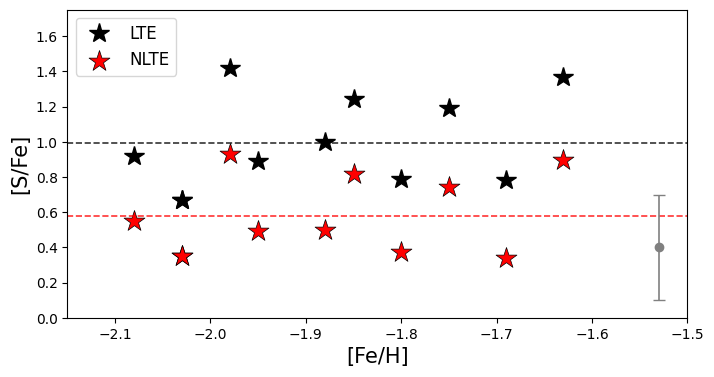}
    \caption{[S/Fe] vs. [Fe/H] diagram of the stars in the Car dSph galaxy. LTE (black) and NLTE (red) results are compared, with their respective mean values indicated by dotted lines of the same colors. A typical (median) error bar is plotted in the lower right corner. Stars 28 and 33 have identical [Fe/H] and [S/Fe] values, so 11 stars appear as 10 points.}
    \label{fig:sfe_lte_vs_nlte}
\end{figure}

We measured S abundances for 11 stars of the Car dSph galaxy. 
Figure \ref{fig:sfe_lte_vs_nlte} compares the [S/Fe] results before (black) and after the NLTE corrections (red). We adopted A(S)$_\odot = 7.16$ and A(Fe)$_\odot = 7.52$ in the bracket notation\footnote{[Fe/H]\,=\,A$_*$(Fe)\,/\,A$_*$(H)\,--\,A$_{\rm{\odot}}$(Fe)\,/\,A$_{\rm{\odot}}$(H).}.The LTE values are high, with a mean [S/Fe]$_{\rm LTE}$ = 0.99 $\pm$ 0.25 (black line in Fig. \ref{fig:sfe_lte_vs_nlte}). 
Such a value is hard to reconcile with ccSN nucleosynthesis, whose models predict [$\alpha$/Fe] plateaus well below this level \citep{1995ApJS..101..181W, 2018ApJS..237...13L, 2020ApJ...900..179K}. 
After applying NLTE corrections, the mean abundance drops to [S/Fe]$_{\rm NLTE} = 0.58 \pm$ 0.22 (red line in Fig. \ref{fig:sfe_lte_vs_nlte}), in agreement with the range expected for a ccSN-dominated $\alpha$-element.\\
Over the metallicity range, we see no clear trend of [S/Fe]$_{\rm NLTE}$ with [Fe/H]. 
In particular, we see no knee marking the onset of SNe Ia enrichment. The star-to-star scatter (0.22 dex) is smaller than the representative uncertainty ($\sim$0.3 dex), so we cannot claim any intrinsic dispersion or exclude a shallow trend hidden by the errors. 

Car's SFH is episodic, shaping the [$\alpha$/Fe] versus [Fe/H] pattern.
The oldest stellar population ($>$ 8 Gyr) shows halo-like [Mg/Fe] and [Ca/Fe] ($\sim$ 0.3 to 0.4 dex) at [Fe/H] $\leq -2.5$ \citep{2008AJ....135.1580K, venn2012}.
\cite{2014A&A...572A..10D} defined a possible $\alpha$ knee at [Fe/H] $\sim -2.5$, which is at a lower metallicity than in Scl and the MW halo at [Fe/H] $\sim -1.8, -1.0$, respectively \citep{2009ARA&A..47..371T}.
The intermediate-age population (2-8 Gyr) formed after a 3-4 Gyr quiescent phase
from gas that was metal-poor ([Fe/H] $\sim -1.8$), but $\alpha$-enriched ([Mg/Fe] $\sim$0.4) and its [Mg/Fe] drop to subsolar values between [Fe/H] $\sim -1.8$ and $-1.2$. This trend has been interpreted as an offset sequence rather than a clearly defined second $\alpha$ knee \citep{2008AJ....135.1580K, venn2012, 2014A&A...572A..10D}.
Without stellar ages, we cannot associate individual stars with a specific star-forming episode, but our S sample lies in the metallicity range in which the oldest population has already passed its knee.

\begin{figure}[t]
    \centering
    \includegraphics[width=1\linewidth]{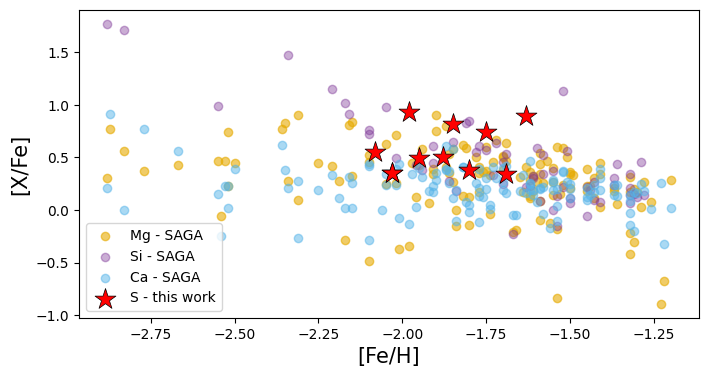}
    \caption{Comparison between our results and the [$\alpha$/Fe] abundances obtained by SAGA \citep{saga} in the Car dSph galaxy.} 
    \label{fig:alpha}
\end{figure}

\begin{figure}
    \centering
    \includegraphics[width=1\linewidth]{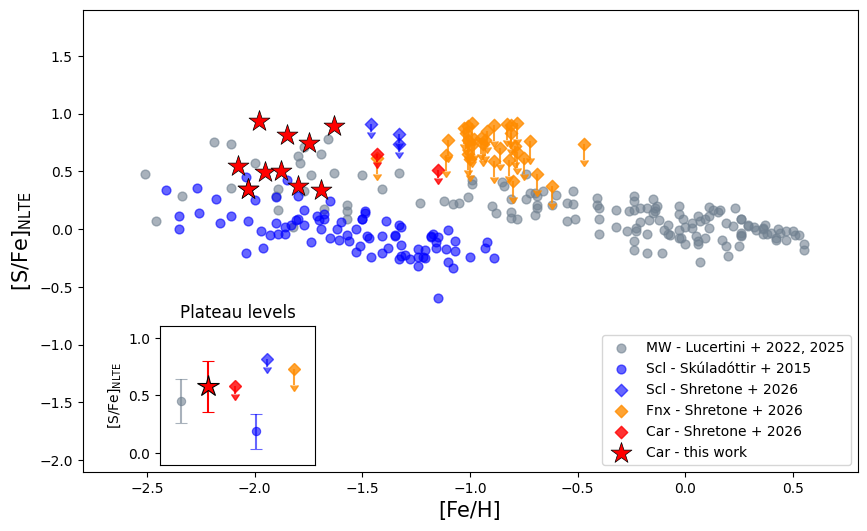}
    \caption{Comparison of the MW (gray points from \citealt{2022A&A...657A..29L, 2025A&A...695A..36L}) with the Car, Scl, and Fnx dSph galaxies on the [S/Fe] vs. [Fe/H] plane. Car measurements are shown in red, with stars and diamonds representing this work and \cite{2026ApJ...998..117S}, respectively. Scl literature data are shown in blue, with dots and diamonds corresponding to \cite{2015A&A...580A.129S} and \cite{2026ApJ...998..117S}, respectively. Fnx results from \cite{2026ApJ...998..117S} are represented by orange diamonds. The magnified inset shows the comparison between the plateau levels (mean [S/Fe]$_{\rm NLTE} \pm \sigma$) of the different samples, colored according to the legend.}
    \label{fig:car_vs_all}
\end{figure}

Figure \ref{fig:alpha} compares our [S/Fe]$_{\rm NLTE}$ results with those for other $\alpha$-elements available in the Stellar Abundances for the Galactic Archaeology Database (SAGA; \citealt{saga}).
Our measurements are consistent within uncertainties with the [Mg/Fe], [Si/Fe], and [Ca/Fe] values, indicating that S behaves as an $\alpha$-element in the Car dSph galaxy.
The SAGA data show relatively large scatter at low metallicities, particularly for Mg and Ca, followed by a tighter trend at higher metallicities.
To investigate the trend of $\alpha$-elements with metallicity in Car, we divided the data into 0.1 dex [Fe/H] bins. For each bin, we calculated the mean [Fe/H] and [$\alpha$/Fe], together with the standard error of the mean $\alpha$-element abundances.
We then performed a linear regression on the binned abundance measurements to quantify the overall trend with metallicity.  
A decreasing trend of Mg, Si, and Ca with slopes of $-0.27 \pm 0.06$, $-0.98 \pm 0.11$, and $-0.24 \pm 0.07$, respectively, can be found around $-2.5 <$ [Fe/H] $< -1.25$.
For S, the small number of measurements leaves the slope of the linear fit poorly constrained, with a large uncertainty. This makes it difficult to establish a reliable linear trend or to determine its steepness. 
However, our measurements of S in Carina seem to lie on a plateau.
To substantiate statistically this visual impression, we
computed Kendall's $\tau$ for our sample, which is 0.11, corresponding
to a probability of the two variables being correlated of 36\%.
This means that the two variables are not correlated; thus, the points lie on a plateau.
In conclusion, our results show that the Car stars are S-enhanced on average at $-2.08 \leq$ [Fe/H] $\leq -1.63$, 
but they cannot resolve the position of a knee. 
\subsection{Car dSph galaxy in the Local Group}
The reliable measurement of cosmic clock elements, such as S, in stars belonging to the building blocks of galaxies is a key aspect of Galactic archaeology. The behavior of S has been extensively investigated across the major components of the MW, including the bulge \citep{griffith2020, 2022A&A...657A..29L}, disk \citep{2016PASJ...68...81T, 2021A&A...647A.162P}, halo \citep{2004A&A...415..993N, 2011A&A...528A...9S, 2022A&A...668A.168C, 2025A&A...695A..36L}, and stellar clusters \citep{2014A&A...568A..29C, 2017A&A...604A.128D, 2023A&A...671A.137L}. 

In contrast, S remains largely unexplored in LG dSph galaxies, leaving its chemical evolution in these systems poorly constrained.
\cite{2015A&A...580A.129S} derived accurate S abundances in stars of the Scl dSph galaxy, using S lines of Mult. 1 in high-resolution FLAMES/GIRAFFE spectra.
According to this work, the [S/Fe] versus [Fe/H] diagram of the Scl dSph shows tentative evidence of a plateau at [Fe/H] $\leq -2.0$, followed by a progressive decrease to subsolar values around [Fe/H] $\sim -1.5$.
The decline occurs at lower metallicities than the MW, supporting a less efficient SFH in Scl dSph.
Recently, the APOGEE DR17 survey presented an upper limit for S abundances in stars of Scl, Car, and Fornax (Fnx) dSph galaxies \citep{2026ApJ...998..117S}.
The APOGEE samples are supersolar, with a mean [S/Fe] $> 0.73$ dex, because line detection was driven by very high [S/Fe] values that were false positives caused by spectral noise and sky or telluric contamination.
Indeed, these authors found no reliable detections after visually inspecting the spectra, leading them to conclude that their data did not yield bona fide abundance determinations useful for constraining the S evolution in these systems.

Figure \ref{fig:car_vs_all} compares our NLTE results with the MW \citep{2022A&A...657A..29L, 2025A&A...695A..36L}, Scl \citep{2015A&A...580A.129S} and the upper limits from \cite{2026ApJ...998..117S}.
The magnified inset shows the plateau level of the different systems.
Our results appear consistent with those of \cite{2026ApJ...998..117S}, although their values should be interpreted with caution. 
In this context, a direct comparison is of limited value, although a tentative theory can be drawn. If the actual abundances of APOGEE stars are close to their upper limits, the Car plateau would extend to higher metallicities than those covered by our sample.
If instead the true S abundances are well below the upper limits, we can tentatively assume that the knee of Car would lie between our most metal-rich star and the \cite{2026ApJ...998..117S} sample around [Fe/H] $\sim -1.5$. Distinguishing between these two scenarios requires reliable S detections at [Fe/H]$ > -1.6$.
In the metallicity range covered by our sample, the S plateau of Car dSph ([S/Fe] $= 0.58 \pm 0.22$) agrees with that of the MW ([S/Fe] $= 0.45 \pm 0.19$, \citealt{2025A&A...695A..36L}).
Since S is produced mainly by massive stars, this agreement indicates that the massive-star initial mass function (IMF) in Car's earliest epoch was similar to that of the early Galactic halo.
Together with the behavior of Mg, Si, and Ca (Sect. \ref{sec:4.1}), it indicates that S is a normal $\alpha$-element in Car dSph, tracing ccSN enrichment.
In contrast, Scl shows a lower plateau ([S/Fe] $= 0.19 \pm 0.15$, \citealt{2018A&A...615A.137S}) than Car, and at fixed [Fe/H] between $-2.1$ and $-1.6$, Car stars are systematically more S-rich.
The two systems also differ in the onset of the decline. 
In Scl, [S/Fe] begins to drop at [Fe/H] $\lesssim -$2.0 \citep{2018A&A...615A.137S}, whereas Car stars still remain on the plateau up to  [Fe/H] $\sim -1.6$. 
This is qualitatively consistent with the different SFH of these two systems. 
Scl formed stars over a long, continuous period, so SNe Ia could contribute iron early on. Car’s episodic history, with an old population and an intermediate-age one formed after a quiescent phase from metal-poor, $\alpha$-enriched gas \citep{2008AJ....135.1580K, venn2012, 2014A&A...572A..10D}, could instead produce a population with high [$\alpha$/Fe] at relatively high [Fe/H]. 

In conclusion, our results do not show that [S/Fe] behaves as a universal $\alpha$-element tracer in dSphs. 
The difference between Car and Scl suggests that the absolute S level at a given [Fe/H] depends on the SFH of the system.
However, Car and Scl are not sufficient to generalize, and the S measurements for Fnx by \cite{2026ApJ...998..117S} require higher-quality verification before they can serve as a third reference.

\section{Conclusions}
We presented the first S abundances in stars of the Car dSph galaxy, derived from FLAMES/GIRAFFE spectra of the \ion{S}{i} line at 921.2 nm. 
We measured A(S) in 11 RGB stars, covering the metallicity range $-2.08 \leq$ [Fe/H] $\leq -1.63$, with a median uncertainty of $\sim 0.3$ dex dominated by the EW measurement.
Following \cite{2005PASJ...57..751T}, we derived mean NLTE corrections of about $\sim -0.41$ dex, which decrease the mean [S/Fe]$_{\rm LTE}$ = $0.99 \pm 0.25$ to [S/Fe]$_{\rm NLTE}$ = $0.58 \pm 0.22$, a value consistent with ccSN enrichment.

In the metallicity range covered by our targets, our [S/Fe]$_{\rm NLTE}$ measurements describe a
plateau and do not allow us to locate a knee, although a shallow decline hidden by the errors cannot be excluded. Also, the S enhancement follows that of Mg, Si, and Ca within the uncertainties.

The Car plateau agrees with the MW one, suggesting that Car at the earliest epoch and the early Galactic halo had a similar IMF.
In contrast, Car appears S-rich relative to Scl, which may reflect differences in the two systems' SFHs.

We conclude that S behaves as the other $\alpha$-elements in dSphs and is a good tracer of ccSN enrichment. 
Extending the sample to higher metallicities would better constrain the plateau level and the knee position and probe S behavior in the stellar populations formed during Car's episodic SFH. 
Finally, we need to derive S abundances in other dSphs to establish how S depends on the host system's SFH and investigate its chemical evolution in the LG.

\begin{acknowledgements}
This paper is based on data collected with the Very Large Telescope (VLT) at the European Southern Observatory (ESO) on Paranal, Chile (ESO Program ID 110.2435.001).
L.M. gratefully acknowledges support from ANID FONDECYT Regular Project n.1251809.
\end{acknowledgements}

\bibliographystyle{aa}
\bibliography{biblio}

\begin{appendix}

\onecolumn   

\section{Additional tables.}  
\vspace{0.5cm}

\begingroup
\small
\setlength{\tabcolsep}{3pt}
\topcaption{Coordinates, photometry, atmospheric parameters, and radial velocities of the sample from the literature. The $\Delta$RV column reports the additional shift used to align the stellar spectra with the rest-frame wavelengths.}
\label{tab:data}

\tablefirsthead{\toprule \toprule
N & Star & RA & DEC & $G$ & $BP-RP$ & $T_{\rm eff}$ & $\sigma_{T_{\rm eff}}$ &
$\log(g)$ & $\sigma_{\log(g)}$ & [Fe/H] & $\sigma_{\rm [Fe/H]}$ & RV &
$\sigma_{\rm RV}$ & $\Delta$RV & Reference \\
& & [hh:mm:ss] & [$\deg$:$'$:$''$] & [mag] & [mag] & [K] & [K] & [cgs] & [cgs] &
[dex] & [dex] & [km/s] & [km/s] & [km/s] & \\
\midrule}

\tablelasttail{\\\midrule \bottomrule}

\begin{supertabular}{llcccccccccccccl}
    1 & 2 & 06:41:57.81 & $-$50:59:53.1 & 17.21 & 1.59 & 4303 & 103.0 & 0.62 & 0.19 & $-1.63$ & 0.12 & 224.30 & 0.30 & 7.70 & [1] \\
    2 & 10 & 06:41:46.37 & $-$51:01:22.7 & 17.44 & 1.49 & 4379 & 97.0 & 0.78 & 0.21 & $-2.08$ & 0.15 & 212.96 & 1.00 & 2.04 & [1] \\
    3 & 12 & 06:41:36.48 & $-$50:56:23.2 & 17.47 & 1.49 & 4365 & 98.0 & 0.76 & 0.21 & $-1.62$ & 0.17 & 227.93 & 0.05 & & [1],[4] \\
    4 & 16 & 06:40:56.96 & $-$50:58:38.3 & 17.72 & 1.45 & 4440 & 86.0 & 0.92 & 0.22 & $-1.75$ & 0.17 & 218.61 & 0.25 & & [1],[2],[4] \\
    5 & 18 & 06:40:58.04 & $-$51:02:00.1 & 17.52 & 1.46 & 4460 & 56.0 & 0.79 & 0.18 & $-1.80$ & 0.14 & 224.68 & 0.93 & 1.32 & [1],[4] \\
    6 & 19 & 06:40:58.46 & $-$50:53:35.3 & 17.35 & 1.54 & 4376 & 60.0 & 0.71 & 0.19 & $-1.51$ & 0.15 & 225.37 & 0.48 & & [1],[3],[4] \\
    7 & 23 & 06:41:10.54 & $-$50:55:52.9 & 17.58 & 1.50 & 4410 & 93.0 & 0.84 & 0.22 & $-1.69$ & 0.18 & 232.41 & 0.26 & 4.59 & [1],[4] \\
    8 & 25 & 06:41:14.70 & $-$50:51:10.0 & 17.23 & 1.49 & 4362 & 71.0 & 0.60 & 0.15 & $-1.83$ & 0.16 & 220.21 & 0.39 & 1.79 & [1],[3] \\
    9 & 26 & 06:41:15.46 & $-$51:01:15.9 & 17.63 & 1.38 & 4540 & 54.0 & 0.96 & 0.22 & & &
    225.08 & 1.00 & & [1],[3] \\
    10 & 27 & 06:41:16.30 & $-$51:00:18.6 & 17.73 & 1.45 & 4501 & 47.0 & 0.92 & 0.20 & $-2.03$ & 0.16 & 221.79 & 0.02 & & [1],[2],[4] \\
    11 & 28 & 06:41:16.76 & $-$51:00:54.0 & 17.35 & 1.48 & 4368 & 62.0 & 0.69 & 0.18 & $-2.03$ & 0.18 & 220.19 & 0.97 & & [1],[4] \\
    12 & 30 & 06:41:17.92 & $-$50:57:20.3 & 17.91 & 1.41 & 4540 & 40.0 & 1.02 & 0.21 & $-2.18$ & 0.19 & 231.95 & 0.04 & & [1],[4] \\
    13 & 32 & 06:41:21.97 & $-$51:03:43.2 & 17.35 & 1.49 & 4382 & 62.0 & 0.69 & 0.18 & $-1.95$ & 0.12 & 219.09 & 0.53 & & [1],[4] \\
    14 & 33 & 06:41:27.18 & $-$51:00:18.3 & 17.29 & 1.53 &4356 & 65.0 & 0.65 & 0.18 & $-2.03$ & 0.16 &232.46 & 0.09 & 3.54 & [1],[2],[4] \\
    15 & 34 & 06:41:27.54 & $-$51:00:34.8 & 18.29 & 1.31 &4602 & 62.0 & 1.24 & 0.25 & $-1.98$ & 0.15 &236.77 & 0.95 & 6.23 & [1],[4] \\
    16 & 35 & 06:41:36.89 & $-$50:50:07.2 & 17.46 & 1.48 &4388 & 95.0 & 0.75 & 0.21 & $-1.66$ & 0.16 &231.81 & 0.53 & 8.19 & [1] \\
    17 & 36 & 06:41:37.65 & $-$51:01:43.6 & 17.57 & 1.47 &4417 & 92.0 & 0.84 & 0.22 & $-2.12$ & 0.16 &231.04 & 0.56 & 7.00 & [1] \\
    18 & 38 & 06:41:40.83 & $-$50:54:45.7 & 18.19 & 1.34 &4615 & 33.0 & 1.17 & 0.23 & $-2.45$ & 0.28 &235.54 & 1.23 & & [1],[2],[4] \\
    19 & 40 & 06:41:46.00 & $-$50:51:00.5 & 17.79 & 1.41 &4515 & 44.0 & 0.96 & 0.20 & $-2.60$ & 0.22 &225.93 & 1.00 & & [1],[2],[4] \\
    20 & 41 & 06:41:47.63 & $-$50:59:44.1 & 17.73 & 1.45 &4472 & 86.0 & 0.92 & 0.22 & $-1.88$ & 0.16 &222.47 & 0.05 & 1.53 & [1],[4] \\
    21 & 42 & 06:41:49.59 & $-$50:56:11.3 & 18.16 & 1.29 &4637 & 35.0 & 1.26 & 0.25 & $-1.74$ & 0.22 &222.47 & 1.91 & & [1],[4] \\
    22 & 45 & 06:41:53.85 & $-$50:58:11.0 & 17.45 & 1.48 &4441 & 57.0 & 0.78 & 0.18 & $-2.47$ & 0.19 &216.77 & 1.00 & & [1],[3],[4] \\
    23 & 46 & 06:41:54.08 & $-$50:57:56.7 & 17.97 & 1.31 &4589 & 41.0 & 1.15 & 0.24 & $-2.43$ & 0.19 &226.80 & 0.78 & & [1],[4] \\
    24 & 49 & 06:41:57.64 & $-$50:59:32.7 & 17.54 & 1.50 &4405 & 94.0 & 0.83 & 0.22 & $-1.85$ & 0.19 &222.52 & 0.58 & 3.48 & [1],[4] \\
    25 & 53 & 06:42:17.43 & $-$50:55:55.2 & 17.38 & 1.49 &4367 & 97.0 & 0.71 & 0.20 & $-1.87$ & 0.14 &223.34 & 0.20 & & [1],[3],[4] \\
    26 & MKV0458 & 06:41:58.19 & $-$50:48:58.00 & 18.12 & 1.32 &4520 & & 1.10 & & $-1.60$ & &227.10 & 1.20 & & [2] \\
    27 & MKV0596 & 06:41:18.04 & $-$50:53:11.40 & 18.60 & 1.23 &4660 & & 1.50 & & $-1.50$ & &227.00 & 0.50 & & [2] \\
    28 & MKV0628 & 06:40:35.37 & $-$50:54:07.60 & 17.85 & 1.46 &4380 & & 1.00 & & $-1.65$ & &220.40 & 1.70 & & [2] \\
    29 & MKV0698 & 06:41:26.09 & $-$50:55:43.70 & 17.16 & 1.57 &4130 & & 0.55 & & $-1.50$ & &
    217.10 & 7.40 & 5.10 & [2] \\
\end{supertabular}
\par\footnotesize Note 1: [1]=\cite{fabrizio2012}, [2]=\cite{lemasle2012},
[3]=\cite{venn2012}, [4]=\cite{norris2017}.
\endgroup

\twocolumn

\section{Monte Carlo test.} \label{apx:MC}
\begin{figure}[h]
    \centering
    \includegraphics[width=0.9\linewidth]{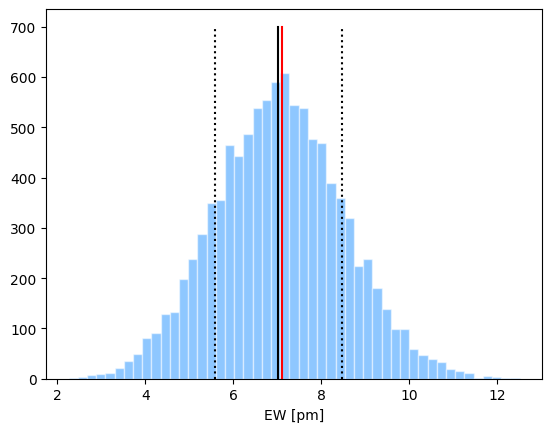}
    \caption{Distribution of the EW of the \ion{S}{i} line at 921.2 nm measured in the Monte Carlo test. The solid black line marks the mean EW of the noised fits (7.02 pm), the red line the EW measured on the un-noised one (7.11 pm), and the dotted lines the $\pm 1 \sigma$ intervals.}
    \label{fig:MC}
\end{figure}

To estimate the uncertainty on the EW of the \ion{S}{i} line at 921.2 nm, we performed a Monte Carlo test on a synthetic spectrum computed with ATLAS\,9 and Synthe \citep{K05} for a model representative of our Car dSph targets (
\teff = 4400 K, \logg = 1.0, [Fe/H] = - 2.0, [$\alpha$/Fe] = +0.4, $\xi$ = 2.0 \kms) with [S/Fe]$_{\rm LTE}$ = 0.8.
The spectrum was broadened to the resolution of the HR22B FLAMES/GIRAFFE setup (R = 34200). 
We then generated 10000 realizations, each obtained by:
\begin{itemize}
    \item resampling the spectrum onto a 0.011 nm pixel grid after applying a random sub-pixel offset to the pixel wavelengths, uniformly distributed within $\pm$1 pixel;
    \item injecting Poisson noise corresponding to S/N = 20;
    \item normalizing the spectrum with a straight line through the mean flux of two continuum windows on either side of the line (920.733 – 920.793 nm and 921.555 – 921.660 nm);
    \item measuring the EW by fitting a Gaussian over 921.2504 – 921.3310 nm.
\end{itemize}
\noindent
The resulting distribution (Fig. \ref{fig:MC}) is close to Gaussian, with a mean EW of 7.02 pm, consistent with the noise-free value of 7.11 pm, and a standard deviation of 1.45 pm (thus 21\% of the EW).

\end{appendix}

\end{document}